\documentclass[12pt]{article}
\usepackage{graphicx, hyperref, float}
\usepackage{amsmath}

\usepackage[font=footnotesize,labelfont=bf]{caption}

\begin{document}

\begin{center}
        \sf {\Large {\bfseries A compartmental radiobiological model of vascular damage and indirect cell death in hypofractionated radiotherapy}} \\
    
    \vspace*{10mm}
    Juan Pardo-Montero$^{1,2,*}$, Pedro Otero-Casal$^{1,3}$ \\
    $^1$Group of Medical Physics and Biomathematics, Instituto de Investigación Sanitaria de Santiago (IDIS), Santiago de Compostela, Spain \\
    $^2$Department of Medical Physics, Complexo Hospitalario Universitario de Santiago, Santiago de Compostela, Spain\\
    $^3$Department of Particle Physics, Universidade de Santiago de Compostela, Santiago de Compostela, Spain
    \vspace{5mm}\\
    Version typeset \today\\
\end{center}

\setcounter{page}{1}
\pagestyle{plain}

* E-mail:  juan.pardo.montero@sergas.es \\

\vspace{10pt}

	
\begin{abstract}

There is experimental evidence that high doses of radiation, like those delivered in Stereotactic Body Radiation Therapy (SBRT), cause significant tumor vascular damage. This damage leads to capillary collapse, localized cell starvation and subsequent \emph{indirect} cell death. Incorporating these indirect mechanisms into radiobiological response models may assist in the interpretation of experimental data, and could be useful in the optimization of hypofractionated schedules. Some early studies have investigated the modeling of vascular damage. These models were rather mechanistic and computationally demanding, capable of providing interesting insights, but with limited direct applicability in the analysis of preclinical/clinical data. In this work, we extend a phenomenological compartmental dose-response model developed originally by Jeong, Shoghi and Deasy (and well validated with clinical data by them and other groups in follow-up studies) to investigate reoxygenation, and we include the potential effect of vascular damage by radiation. We do so by including time-dependent compartment capacities capturing the collapse and the subsequent recovery of the tumor vascular system, with compartment dynamics that are dose dependent. The model assumptions were validated using a previous mechanistic model of vascular damage based on numerically solving the reaction-diffusion equation of oxygen in tissues. Then, the model was fitted to experimental \emph{in vivo} data of \emph{indirect} tumor cell death from single-fraction treatments with doses ranging from 10 to 30 Gy. The model accurately reproduces the post-irradiation temporal drop in surviving fraction attributed to vascular collapse. This model provides a simple, computationally efficient framework to analyze the role of vascular damage in the response to hypofractionation.

\end{abstract}

%
\vspace{2pc}

\section{Introduction} \label{section_intro}

Developments in radiotherapy treatment delivery allow high-dose fractions of radiation to be safely delivered to tumors through techniques like Stereotactic Body Radiation Therapy (SBRT), Stereotactic Radiation Surgery (SRS), or High-Dose-Rate Brachytherapy (HDR-BT) \cite{lo2010, nag2004}. While the classical paradigm in radiotherapy response is centered on direct DNA damage described by the linear-quadratic (LQ) model \cite{fowler1989}, evidence suggests that high-dose-per-fraction regimens trigger additional indirect mechanisms of cell death, in particular vascular damage which can cause cell starvation and eventually cell death (\emph{indirect} death). Vascular damage has been experimentally characterized and has been hypothesized to contribute importantly to the good tumor control obtained with hypofractionated treatments \cite{park2012, song2015, song2021, song2023}. While vascular damage at high doses is supported experimentally, its role in tumor control is less clear: several pre-clinical studies have investigated genetically modified tumor mouse models with hyper-radiation-sensitive endothelial cells and claimed that endothelial cell death does not play a significant role in tumor control \cite{moding2015, torok2019, deland2022}; and clinical analyses of the dose-response of prostate cancer to radiotherapy have shown hints of a moderation of the LQ-predicted damage at large doses \cite{datta2018, vogelius2020, juan2023, eva2025}, which seem to point to damage saturation effects like those included in the LQL model, yet do not refute the hypothesis of a possible contribution of vascular damage to tumor control.

The development of radiobiological models that account for these indirect effects is particularly interesting to analyze dose-response data arising from preclinical experiments and clinical trials of hypofractionation. Eventually, such models may play a role in the design of optimal treatment strategies, very much like the role of the classical LQ model in conventional radiotherapy. In this regard, some models incorporating vascular damage have been proposed and investigated \cite{merrem2017, paul2017, pedro2019}. In particular, in a previous work from our group \cite{pedro2019} we developed a mechanistic biomathematical model of vascular damage. That model utilized reaction-diffusion partial differential equations to map oxygen distribution and stochastically simulated capillary collapse and recovery based on the kinetics of death/proliferation of endothelial cells, and \emph{indirect} death arose from cells spending prolonged times under critical hypoxic conditions. This approach provided insights into the dynamics of \emph{indirect} cell death, was successfully fitted to experimental data of vascular damage and indirect cell death reported by Song \emph{et al.} \cite{song2015}, and was ultimately used to investigate phenomenological modifications of the LQ model including vascular damage at large doses \cite{gago2021}. 

Nonetheless, the methodological and computational complexity of that mechanistic model limits its direct applicability in the analysis of preclinical/clinical data. In this regard, simple (yet foundationally solid) phenomenological models may prove more useful. The objective of the present study is to present a phenomenological extension of a compartmental model previously introduced by Jeong \emph{et al.} \cite{jeong2013} to include the effect of vascular damage at large doses per fraction, and to show that it can describe experimental data of vascular damage and indirect cell death. The original model of Jeong \emph{et al.}, which we will refer to as the MSK model in reference to the institution of the authors, was initially developed to investigate the role of reoxygenation in the response to radiotherapy treatments and its interplay with proliferation, and has been well validated with clinical data. We will show that vascular damage can be naturally incorporated in that model, and we will use our previously developed mechanistic model to guide/justify the modifications. Finally, we will fit the modified MSK model including vascular damage (which we will refer to as MSK$_{\rm vd}$) to experimental data reported by Song \emph{et al.} \cite{song2015}, and will hypothesize on the possible effect of the complex interplay between reoxygenation, proliferation and vascular damage in the response to hypofractionated radiotherapy.

\section{Materials and Methods} \label{section_materials}

\subsection{PDE model of vascular damage}

In this section we will briefly introduce the model of vascular damage based on partial differential equations (PDE) presented in Rodríguez-Barbeito \emph{et al.} \cite{pedro2019}, which will be used to guide/justify the phenomenological modifications of the MSK model. For further details, we refer the reader to the original publication.

The oxygenation in a tumor voxel, $u(\mathbf{x}, t)$, is obtained by solving the stationary state reaction-diffusion equation:
\begin{equation}
    D_{O_2} \Delta u(\mathbf{x}, t) = g(u(\mathbf{x}, t))
    \label{eq_u}
\end{equation}
where $D_{O_2}$ is the oxygen diffusion coefficient, and $g$ is the oxygen consumption rate, which follows the Michaelis-Menten kinetics:

\begin{equation}
   g(\mathbf{x}, t) = g_{\rm max}\; g_{\rm rel}(\mathbf{x}, t) \frac{u(\mathbf{x}, t)}{u(\mathbf{x}, t)+k}
\end{equation}
In this equation, $g_{\rm max}$ is the maximum oxygen consumption rate, $k$ is the oxygen pressure for half-maximum consumption rate, and the term $g_{\rm rel}(\mathbf{x}, t)$ accounts for changes in consumption due to death of cells (therefore leading to reoxygenation during treatment).

This equation is solved in two spatial dimensions due to the computational cost of the 3D problem by using the finite element method. The 2D problem was shown to be a good surrogate of the 3D problem for some vascular networks \cite{espinoza2013}. The geometry is filled with capillaries, which follow a heterogeneous lognormal distribution of radii \cite{konerding2001}, until a set \emph{vascular fraction} (defined as the ratio of capillary area to total area) is achieved. The geometry is finally meshed, Dirichlet boundary conditions are applied to the capillaries ($u$=40 mmHg), which therefore act as a source of oxygen, and homogeneous Neumann conditions are applied to the flux of $u$ at the outer boundary of the voxel. 

Radiation kills not only tumor cells but also endothelial cells (EC) forming the wall of the capillaries. EC death causes a pressure drop in the capillary, which if high enough can lead to capillary collapse. If the function of a capillary is destroyed by radiation at any time, that capillary is removed from the set of Dirichlet boundary conditions and it does not behave as an oxygen source anymore. Capillary function can be recovered due to EC proliferation.

Regarding the results obtained with the mechanistic model presented in \cite{pedro2019}, we used the model parameters presented in table 1 of that publication, which correspond with the best fitting parameters to the experimental data reported by Song \emph{et al.} \cite{song2015}.

\subsection{The MSK model}

We refer the reader to the original publication for a detailed presentation of the model. Here we provide a short description for the sake of completeness. The MSK model \cite{jeong2013} is a compartmental model which splits tumor cells into three different compartments according to their oxygenation levels: (P) well-oxygenated cells that are proliferative; (I) intermediate-oxygenated cells, which are not proliferative and are more resistant to radiation due to the oxygen enhancement ratio, $\mathit{OER}_\mathrm{I}$; (H) hypoxic cells, which are not proliferative, are more resistant to radiation due to the $\mathit{OER}_\mathrm{H}$, and undergo death due to extreme hypoxic conditions. This model has been validated with clinical data by the authors \cite{jeong2017, gouw2024, jeong2025} and others \cite{eva2026}. The model is defined by a set of ordinary differential equations for each population $N_i^j$, where $i$ refers to the state of the cells ($i$=(v, d); viable (v) or doomed due to radiation damage (d)), and $j$=(P, I, H) refers to the proliferative (oxic), intermediate, and hypoxic compartments, respectively:

\begin{align}
\frac{{\mathrm d}N_{v}^{P}}{{\mathrm d}t} &= \left( \frac{f_{\mathrm{pro}} \ln(2)}{T_{\mathrm{C}}} \right) N_{v}^{P} \label{eq:N_v_P} \\
\frac{{\mathrm d}N_{d}^{P}}{{\mathrm d}t} &= \left( \frac{(2k_{\mathrm{m}} - 1) f_{\mathrm{pro}} \ln(2)}{T_{\mathrm{C}}} \right) N_{d}^{P} \label{eq:N_d_P} \\
\frac{{\mathrm d}N_{v}^{I}}{{\mathrm d}t} &= 0 \label{eq:N_v_I} \\
\frac{{\mathrm d}N_{d}^{I}}{{\mathrm d}t} &= 0 \label{eq:N_d_I} \\
\frac{{\mathrm d}N_{v}^{H}}{{\mathrm d}t} &= -\left( \frac{\ln(2)}{T_{\mathrm{h}}} \right) N_{v}^{H} \label{eq:N_v_H} \\
\frac{{\mathrm d}N_{d}^{H}}{{\mathrm d}t} &= -\left( \frac{\ln(2)}{T_{\mathrm{h}}} \right) N_{d}^{H} \label{eq:N_d_H}
\end{align}
The parameters $f_{\mathrm{pro}}$, $T_{\mathrm{C}}$, $k_{\mathrm{m}}$ and $T_{\mathrm{h}}$ are the proliferating fraction in the $P$ compartment, the cell cycle time, the survival probability of mitotic doomed cells, and the half-life of cells in the hypoxic compartment, respectively.

Radiation damage is modeled with the LQ model, and affects cells differently according to their oxygenation status (OERs). 
Each radiation dose, $d$, acts as an impulse, moving cells from viable to doomed in each compartment: $N_{\mathrm v}^{j}(t) \rightarrow N_{\mathrm v}^{j}(t) \times \mathit{SF}(d, OER_j)$, $N_{\mathrm d}^{j}(t) \rightarrow N_{\mathrm d}^{j}(t) + N_{\mathrm v}^{j}(t) \times (1-\mathit{SF}(d, OER_j)$).

In the MSK model, the cells are initially distributed among compartments as:

\begin{align}
N_P &= Q_P = \frac{\mathit{GF}}{f_{\mathrm{pro}}} N_{\rm tot} \label{q_p}\\
N_H &= \mathit{GF} \left( 1 - \frac{T_{\mathrm{C}}}{T_{\mathrm{D}} \mathit{GF}} \right) \frac{T_{\mathrm{h}}}{T_{\mathrm{C}}} N_{\rm tot} \label{q_h}
\end{align}
and,

\begin{equation}
N_I = Q_I = N_{\rm tot} - N_P - N_H= \left( 1 - \mathit{GF} \left(\frac{1}{f_{\mathrm{pro}}} + \left(1 - \frac{T_{\mathrm{C}}}{T_{\mathrm{D}} \mathit{GF}} \right) \frac{T_{\mathrm{h}}}{T_{\mathrm{C}}} \right) \right) N_{\rm tot} \label{q_i}
\end{equation}
$\mathit{GF}$ and $T_{\mathrm{D}}$ are the growth fraction  and tumor doubling time, respectively.

The initial number of cells in P and I act as the limited capacities of those compartments, $Q_P$ and $Q_I$. The simulation of tumor response starts with $N_{\rm tot}$ cells, all of which are viable, which are assigned to compartment P until it is filled, then to compartment I until filled, and then to compartment H (if necessary). The death of doomed cells in the P compartment  when trying to undergo mitosis creates vacancies in the P compartment that are instantly filled by cells (if any) shifting from the I compartment (both viable and doomed according to their ratio in the I compartment) and the H compartment (if necessary). The shift from I to P creates vacancies in the I compartment that are instantly filled by cells (if any) moving from the H compartment. This reorganization of the compartments, which is a key feature of the model, shifts cells from poorly oxygenated to well-oxygenated compartments reoxygenating the tumor. 

The MSK model also includes dead cells (due to radiation damage and hypoxia), which are progressively removed from the simulation due to lysis. Dead cells have not been included here for the sake of simplicity, because their dynamics does not affect the dynamics of doomed and viable cells nor do they occupy part of the capacities of compartments P and I (but they would be important if modeling tumor volume dynamics).

\subsection{The modified MSK model to include the effect of vascular damage: MSK$_{\rm vd}$}
\label{sec_msk_vd}

The rationale for including the vascular damage modeling in the MSK model is that progressive endothelial cell death caused by radiation will trigger the collapse of the vascular system of the tumor. This collapse happens soon after the radiation dose \cite{pedro2019}, and will cause a hypoxification of the tumor and trigger indirect cell death. The collapsed vascular system can be recovered in time due to endothelial cell proliferation (this recovery can take days \cite{song2015}). This mechanism of vessel collapse/recovery can be included in the MSK model by using time dependent capacities for compartments P and I, $Q_P(t)$ and $Q_I(t)$: the collapse of the vascular system will decrease the size of compartments P and I, effectively pushing cells to compartment H where they are exposed to death due to severe hypoxia; later, the vascular system will recover with time as will the capacities of P and I.

Following the results for the dynamics of the tumor vascular system after a large dose of radiation presented in \cite{pedro2019}, in this work we will phenomenologically model the size of compartments P and I with the following functional form:

\begin{equation}
\frac{{\mathrm d}Q(t)}{{\mathrm d}t}= 
\begin{cases} 
- \left( \frac{Q_0-Q_{\mathrm{min}}}{t_{\mathrm{min}}} \right) + \mu \left( 1-\frac{Q(t)}{Q_{\rm MAX} }\right) Q(t) & \quad \text{if } t-t_0<t_{\rm min} \\
+ \mu \left( 1-\frac{Q(t)}{Q_{\mathrm{MAX}} }\right) Q(t) & \quad \text{otherwise}
\end{cases}
\label{q_ev}
\end{equation}
In this expression, $Q(t)$ refers to the capacity of either P or I. The first term of the equation models a linear collapse of the capacity due to a radiation dose, while the second term models a logistic recovery of the vascular system and the compartment capacity. $Q_0$ refers to the capacity of the compartment at time $t_0$ when a dose fraction is delivered, $Q_{\mathrm{min}}$ is the minimum capacity due to the vascular collapse induced by that dose, and $t_{\rm min}$ is the time needed to achieve that minimum capacity\footnote{Notice that because the logistic recovery is also active during vascular collapse, $Q(t_{\mathrm{min}}) > Q_{\mathrm{min}}.$}. $\mu$ is the recovery rate and $Q_{\mathrm{MAX}}$ is the maximum achievable capacity which corresponds with the capacity given by equations \ref{q_p} and \ref{q_i} (which are the capacities at $t=0$ when the treatment starts).

Notice that for a single-fraction irradiation delivered at time $t=0$ we have $Q_0=Q(t=0)=Q_{\mathrm{MAX}}$. This is not the case for a fractionated treatment, though, where a new radiation fraction can damage an already damaged vascular system: in this case, assuming that the treatment starts at $t=0$, $Q_{\mathrm{MAX}}=Q(t=0)$ and $Q_0=Q(t_0)$ where $t_0$ is the delivery time of the last fraction and is a running variable during the simulation of the fractionated treatment, updated after each new fraction.

For the functional dependence of $Q_{\mathrm{min}}$ on the radiation dose, $D$, we use a logistic-like function (the Hill function) with no vascular damage in the limit $D\to 0$ and maximum damage in the limit $D\to \infty$:

\begin{equation}
Q_{\mathrm{min}}=Q_0 \left( 1 -\frac{D^m}{D^m + D_{\mathrm{50}}^m} \right)
\label{q_min}
\end{equation}
where $D_{\mathrm{50}}$ is the dose that triggers a collapse of 50\% of the compartment capacity, and $m$ controls the slope of the curve at $D_{\mathrm{50}}$.

For the sake of simplicity and to limit the number of free parameters, we use the same parameters ($t_{\rm min}$, $\mu$, $D_{\mathrm{50}}$, $m$) to describe the dynamics of both compartments P and I.

\begin{figure}[htb]
	\centering
	\includegraphics[width=8cm]{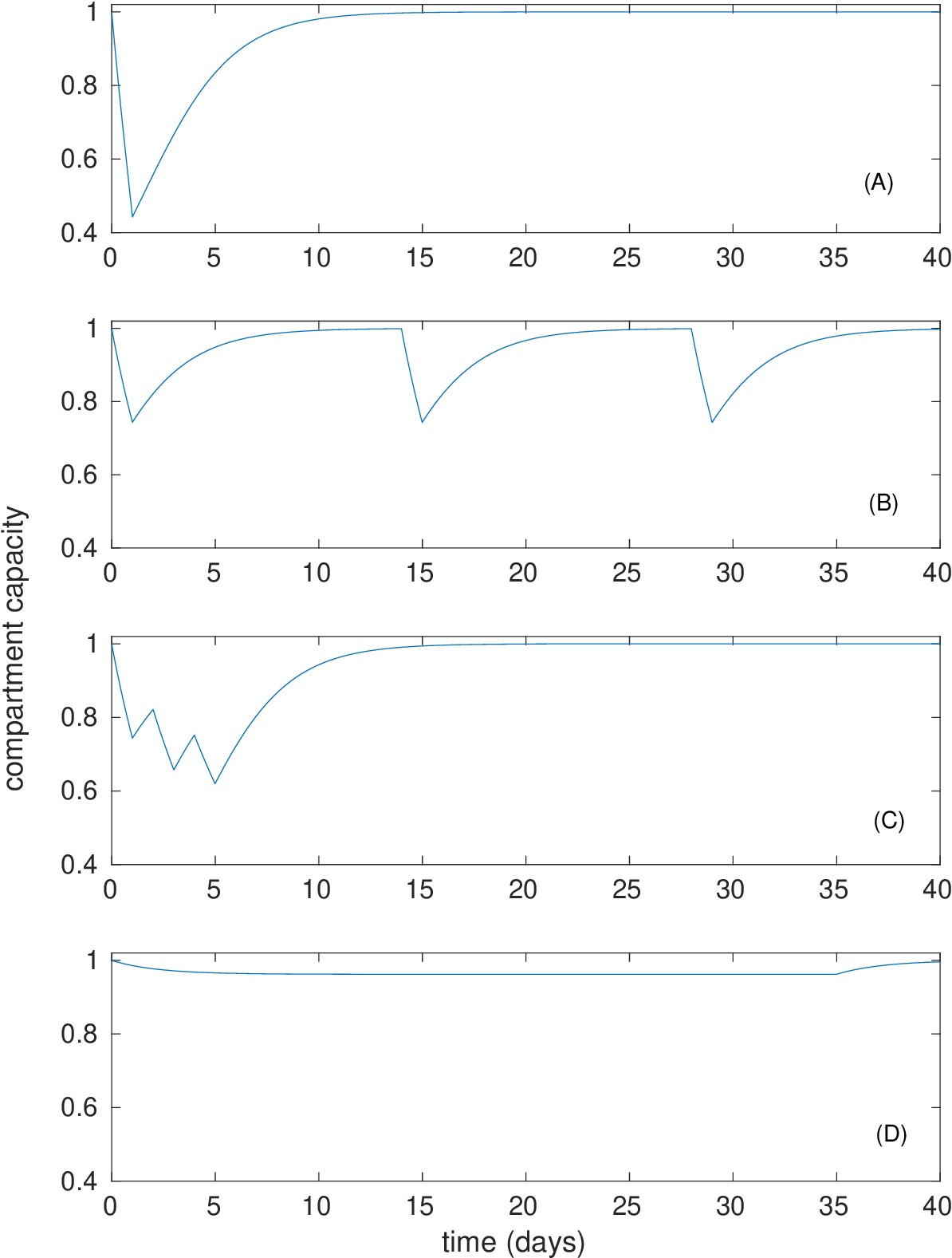}
	\caption{\label{fig_1} Dynamics of the relative compartment capacity caused by vascular damage as described by equation (\ref{q_ev}) for four different schedules: (A) 20 Gy single fraction delivered at $t$=0; (B) 10 Gy $\times$ 3 delivered 2 weeks apart; (C) 10 Gy $\times$ 3 delivered 2 days apart; (D) 2 Gy $\times$ 35 delivered daily. We used $t_{\rm min}$=1 day, $\mu$=0.462 day$^{-1}$, $D_{\mathrm{50}}$=10 Gy, $m$=2.}
\end{figure}

In figure \ref{fig_1} we illustrate the dynamics of the compartment capacity as described by the equations above for a single fraction and a fractionated treatment.

\subsection{Fit to experimental data}

We analyzed the data reported in \cite{song2015} on vascular damage and its effect on the surviving fraction of tumor cells. In that experimental study, tumors grown in mice were irradiated with doses ranging from 10 to 30 Gy. Surviving fractions were evaluated at different times post-irradiation by removing the tumors, dissociating them, and plating the tumor cells. The results showed a decrease of the surviving fraction with time post-irradiation for doses above 15 Gy, which the authors attributed to indirect tumor cell death caused by vascular collapse post-irradiation. Further experiments showed a collapse of the tumor vascular system post-irradiation with large doses. We extracted \emph{SF} vs. time data from that paper (figure 1 in that reference) and analyzed it with the models.

The fit of the MSK and MSK$_{\rm vd}$ models to the experimental data of Song \emph{et al} was performed by minimizing the weighted sum of quadratic differences:
\begin{equation}
\mathit{COST}=\sum_i \sum_j \left( \frac{ \mathit{SF}_{\rm exp}(d_i, t_j) - \mathit{SF}_{\rm model}(d_i, t_j) } {\Delta \mathit{SF}_{\rm exp}(d_i, t_j)} \right)^2
\end{equation}
where $\mathit{SF}_{\rm exp}$ and $\Delta \mathit{SF}_{\rm exp}$ refer to the experimental surviving fractions and their uncertainties, respectively, $\mathit{SF}_{\rm model}$ is the modeled surviving fraction, and $d_i=(10, 15, 20, 30)$ Gy and $t_j=(0, 2, 3, 5)$ days.

The modeled surviving fractions were computed as: 
\begin{equation}
\mathit{SF}_{\rm model}(t)=\frac{N^P_v(t)+N^I_v(t)+N^H_v(t)}{N_{\rm tot}},
\end{equation}
explicitly assuming that doomed cells do not have the capacity of forming colonies when plated. $N_{\rm tot}$ is the total number of cells at the time of irradiation (all viable), previously defined.

In order to fit the experimental data with the MSK/MSK$_{\rm vd}$ models, all model parameters in the MSK/MSK$_{\rm vd}$ models were used as free parameters for data fitting, except for $OER_{\rm I}$ and $OER_{\rm H}$ that were set to 2.5 and 1.37, respectively (as in \cite{jeong2017}), and $N_{\rm tot}$=10$^9$. Therefore, the MSK model has eight free parameters ($\alpha$, $\alpha/\beta$, $T_{\mathrm{D}}$, $T_{\mathrm{C}}$, $T_{\mathrm{h}}$, $f_{\mathrm{pro}}$, $\mathit{GF}$, and $k_{\mathrm{m}}$), and the MSK$_{\rm vd}$ has four extra parameters ($t_{\rm min}$, $\mu$, $D_{\mathrm{50}}$, $m$).

We used the Sobol methodology to investigate the parametric sensitivity of the model, computing first- and total-order Sobol sensitivity indices by using the methodology of Saltelli \emph{et al.} \cite{saltelli2010}. Sensitivity was investigated locally, sampling $5\times 10^4$ combinations of parameters in a hypercube covering $\pm$10\% around the best-fitting values (or fixed values). For each of the $5\times 10^4$ combinations we checked that it produced non-negative initial capacities (equations (\ref{q_h}) and (\ref{q_i})).

\subsection{Calculation of TCPs versus dose and time}

We have investigated the differences that the inclusion of vascular damage in the MSK model causes in the computation of tumor control probabilities. Tumor control probabilities were calculated using the Poisson model \cite{webb1993, jeong2013}:

\begin{equation}
\mathit{TCP}=\exp(-N_v f_s),
\end{equation} 
where $N_v$ accounts for the number of viable cells  simulated with the model at the end of the treatment (summing over all compartments), and $f_s$ denotes the fraction of tumor cells that are stem cells (this parameter was set to 0.01 as in \cite{jeong2013}).

In order to avoid TCP curves that are unrealistically steep, we performed a numerical averaging procedure \cite{webb1993}. A thousand combinations of different parameters were sampled from a normal distribution with mean the reference parameters given in Table \ref{table0} and standard deviation equal to 20\% of each parameter. A different simulation was run for each combination of parameters, and the TCP was computed as the average of those values.

Rather than using the best-fitting parameters to the data of Song \emph{et al.} \cite{song2015}, preclinical data obtained in mice, we used a different set of parameters, reported in Table \ref{table0}. Most of these values match the values employed in the investigation of Jeong \emph{et al.} \cite{jeong2013}, and were used to produce semirealistic clinical TCP curves.

With this methodology we performed a preliminary investigation of how vascular damage can affect TCP curves. Firstly, we investigated the TCP vs. dose curve for treatments delivered at 2 Gy per fraction, which serves as a validation of the model producing realistic TCP curves (slope and dose required to achieve 50\% control). Secondly, we investigated the effect of the interfraction time on the TCP obtained with a treatment delivering 16 Gy $\times$ 3 fractions, with and without vascular damage.

\begin{table}[ht]
\begin{tabular}{|c|c|}
\hline
Parameter & Reference Value\\
\hline
$\alpha$ [Gy$^{-1}$] & 0.4 \\
\hline
$\alpha / \beta$ [Gy] & 10\\
\hline
$\mathrm{OER}_{I}$ & 2.50\\
\hline
$\mathrm{OER}_{H}$ &  1.37\\
\hline
$T_{\mathrm{D}}$ [d] & 60\\
\hline
$T_{\mathrm{C}}$ [d] & 2\\
\hline
$T_{\mathrm{h}}$ [d] & 3\\
\hline
$f_{\mathrm{pro}}$ & 0.5\\
\hline
$\mathit{GF}$ & 0.3\\
\hline
$k_{\mathrm{m}}$ & 0.3\\
\hline
$t_{\mathrm{min}}$ [d]  &  1\\
\hline
$\mu$ [d$^{-1}$] & [0.462, 0.924, 1.848]\\
\hline
$D_{\mathrm{50}}$ [Gy] & [10, 15, 20] \\
\hline
$m$ & 2\\ 
\hline
$N_{\rm tot}$ & 10$^9$\\ 
\hline
\end{tabular}
\caption{Reference parameters for the computation of tumor control probabilities.}
\label{table0}
\end{table}

\section{Results and discussion} \label{section_results}

\subsection{Computational validation of the MSK$_{\rm vd}$ model}

\begin{figure}[tb]
	\centering
	\includegraphics[width=12cm]{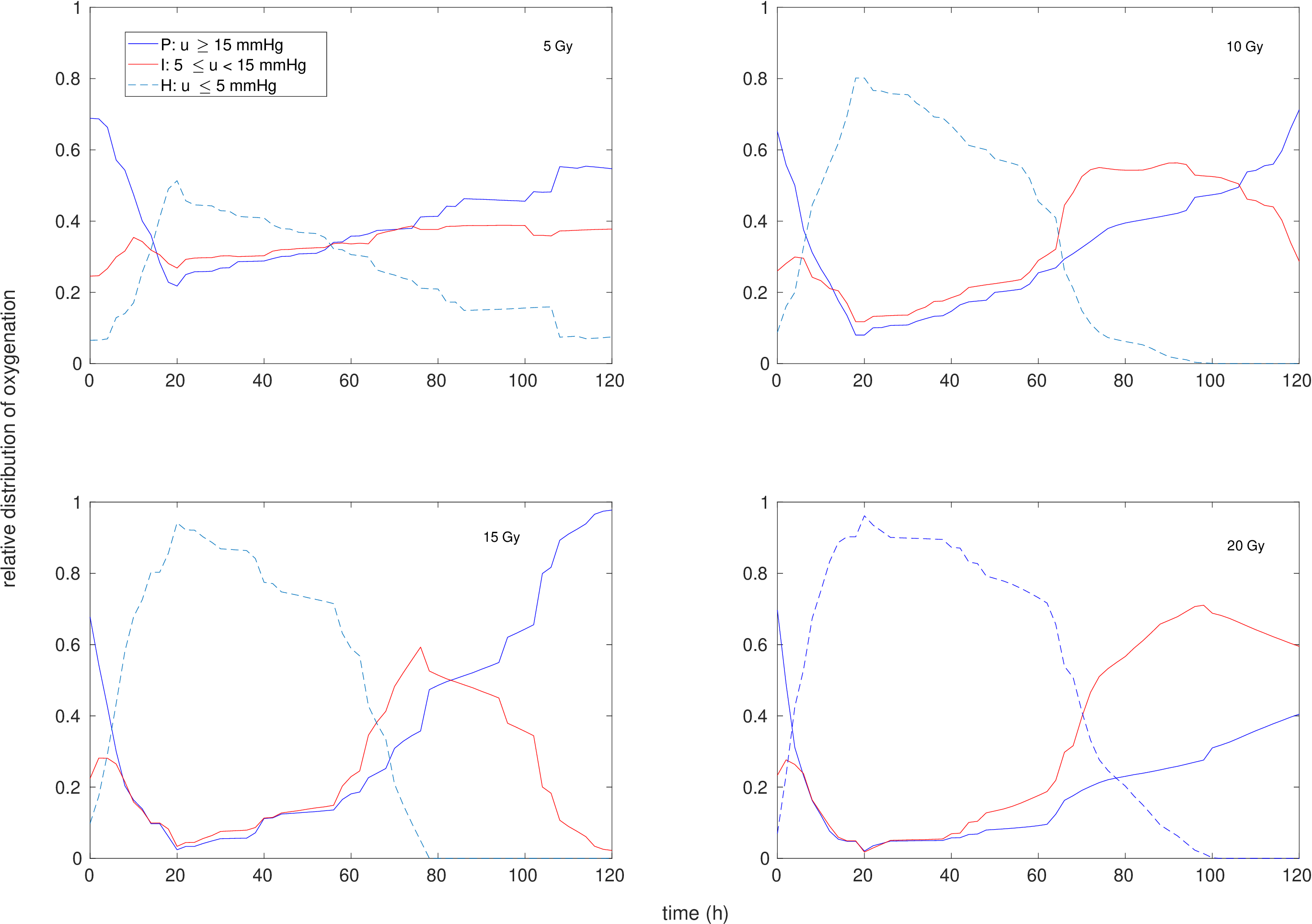}
	\caption{\label{fig_2} Simulation of the dynamics of oxygenation compartments P, I and H (defined \emph{ad hoc} as oxygenation levels above 15 mmHg, between 5 and 15 mmHg, and below 5 mmHg, respectively) for single-fraction doses of 5, 10, 15 and 20 Gy. This study was performed by solving equation (\ref{eq_u}) in a 2D square domain of 1 mm$^2$ with vascular fraction 0.04 and using the vascular damage model presented in \cite{pedro2019} and the parameters shown in that article.}
\end{figure}

In figure \ref{fig_2} we present the dynamics of the voxel fraction with different oxygenations as a surrogate of tumor oxygenation compartments P, I and H. The calculation was done for different doses with the mechanistic model presented in \cite{pedro2019}. For the purpose of this work, the compartments have been defined \emph{ad hoc} as the fraction of the voxel with oxygenations lying in the following ranges:

\begin{align*}
H &: \quad u < 5 \; \text{mmHg} \\
I &: \quad 5 \; \text{mmHg} \le u < 15 \; \text{mmHg} \\
P &: \quad 15 \; \text{mmHg} \le u
\end{align*}

It is observed that right after radiotherapy, compartment P sharply decreases (in a dose dependent way) until $t \sim 20$ h, and then progressively recovers. Compartment $I$ follows a similar trend, yet there are some notable differences. First, compartment I seems to be less affected by radiation than compartment P, and it presents a different trend in the earlier moments after radiation, increasing rather than decreasing. The underlying cause is that baseline well oxygenated regions (in P) can become less well oxygenated (but not hypoxic) by the death of a nearby vessel. Therefore, vessel death can act as both a source (from P to I) and a sink (from I to H) on the I compartment. Earlier after radiation, the source term dominates and therefore the increase in I. After $t \sim20$h the compartment I progressively recovers as well. Finally, the decrease of P and I is accompanied by an increase of compartment H, and the recovery of P and I is accompanied with a decrease of compartment H.

Notice that the variables represented in this figure (dynamics of the voxel fraction with different oxygenation levels, which is associated with the percentage of cells in a given oxygenation state) do not correspond exactly with the capacity of the compartments in the MSK/MSK$_{\rm vd}$ models, but are a good surrogate especially for earlier times. At later times, a large fraction of the tumor cells will be dead and the remaining cells well oxygenated, therefore H and I tend to zero and P tends to one: this does not imply that the capacity of compartment I tends to zero, rather that it is empty.

In supplementary figure \ref{fig_a1} we show an example of the evolution in time of the oxygenation in a 2D voxel irradiated with 10 Gy. The fast vascular collapse and hypoxification, and the following vascular recovery and reoxygenation are easily noticeable.

\begin{figure}[tb]
	\centering
	\includegraphics[width=10cm]{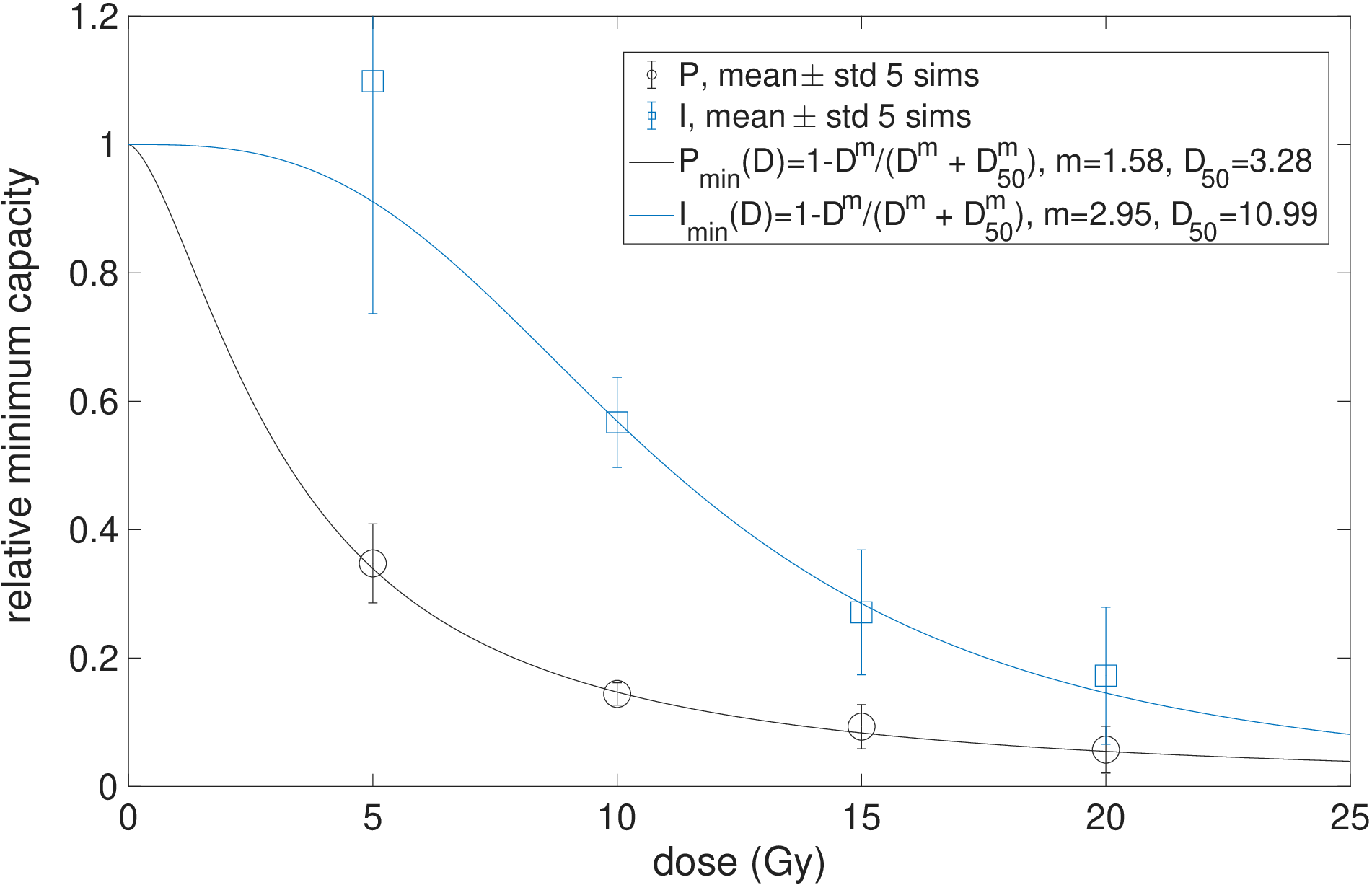}
	\caption{\label{fig_3} Minimum of $P(t)$ and $I(t)$ (relative to their value pre-irradiation) versus the radiation dose. We present the mean and standard deviation of five different experiments (all of them with the same set of parameters but different vascular networks). Solid lines represent the fit to equation (\ref{q_min}).}
\end{figure}

In figure \ref{fig_3} we plot the minimum of $P(t)$ and $I(t)$ (relative to their value pre-irradiation) versus the radiation dose. We present the mean and standard deviation of five different experiments (all of them with the same set of parameters but different vascular networks). Equation (\ref{q_min}) was fit to the data, and it showed a remarkably good fit. 

These results qualitatively support the modeling of vascular damage in the MSK$_{\rm vd}$ model, given by equations (\ref{q_ev}) and (\ref{q_min}). Notice that the hypothesis made in section \ref{sec_msk_vd} that compartments P and I will behave in the same way does not seem to hold as discussed above. Nonetheless, for the sake of simplicity and to limit the number of free parameters, we use the same set of parameters to describe the dynamics of both compartments P and I.

\subsection{Fit to the experimental data of Song \emph{et al.}}

Both the MSK and MSK$_{\rm vd}$ models were fitted to the experimental data, the rationale for fitting the MSK model being that although the model does not include vascular damage, it includes indirect cell death of hypoxic cells in the H compartment, and therefore can model a time-dependent surviving fraction.

\begin{figure}[tb]
	\centering
	\includegraphics[width=14cm]{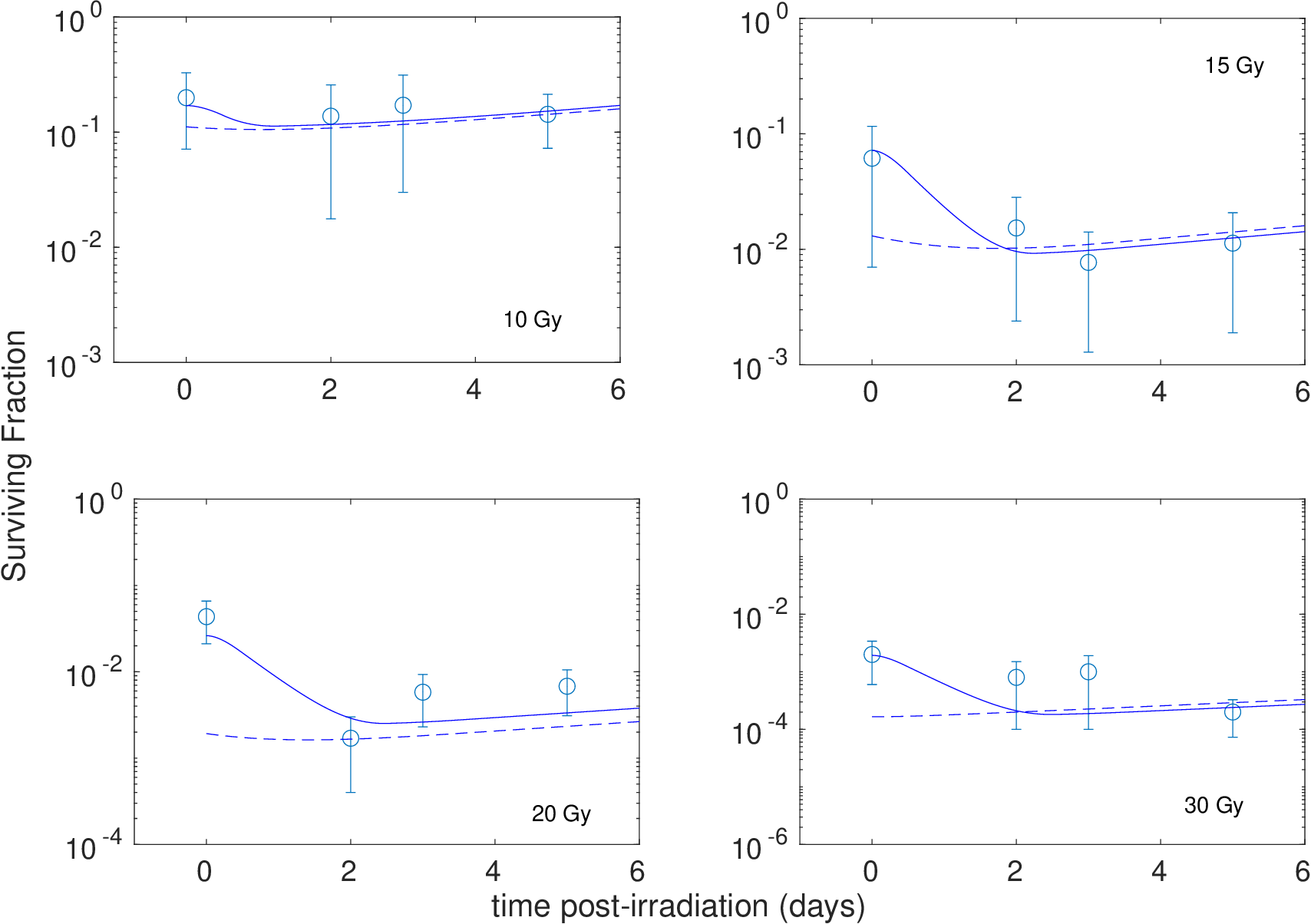}
	\caption{\label{fig_4}Fit of the MSK (dashed lines) and MSK$_{\rm vd}$ (solid lines) models to the experimental data ($\circ$) reported by Song \emph{et al.} \cite{song2015}: surviving fraction versus time for different single dose irradiations (10, 15, 20 and 30 Gy).}
\end{figure}

The results of the fit are presented in figure \ref{fig_4} while the best-fitting parameter values are presented in table \ref{table1}. The MSK$_{\rm vd}$ can describe the experimental data remarkably well for all doses while the MSK model can reproduce the evolution of the surviving fraction for 10 Gy (where the amount of vascular damage reported in \cite{song2015} is low) but not for larger doses where vascular damage leads to a significant decrease of the surviving fraction with time.

Notice that according to the model there is a significant collapse of the vascular system even at 10 Gy ($D_{\mathrm{50}}$=10.5 Gy), which is not enough to induce significant indirect cell death due to severe hypoxia. This seems in agreement with the study of Park \emph{et al.} \cite{park2012} that found significant evidence of vascular damage for doses above 5 Gy, even if according to Song \emph{et al.} \cite{song2015} indirect death was only significant for doses of 15 Gy or above. 

\begin{table}[ht]
\begin{tabular}{|c|c|c|}
\hline
 & MSK model & MSK$_{\rm vd}$ model \\
\hline
$\alpha$ [Gy$^{-1}$] & 0.022 & 0.150\\
\hline
$\alpha / \beta$ [Gy] & 1.000$^{+}$ & 5.971\\
\hline
$\mathrm{OER}_{I}$ & 2.50$^{*}$ & 2.50$^{*}$\\
\hline
$\mathrm{OER}_{H}$ &  1.37$^{*}$ & 1.37$^{*}$\\
\hline
$T_{\mathrm{D}}$ [d] & 27.912 & 12.592\\
\hline
$T_{\mathrm{C}}$ [d] & 2.000 & 1.742\\
\hline
$T_{\mathrm{h}}$ [d] & 1.024 & 0.500$^{+}$\\
\hline
$f_{\mathrm{pro}}$ & 0.364 & 0.316\\
\hline
$\mathit{GF}$ & 0.316 & 0.176\\
\hline
$k_{\mathrm{m}}$ & 0.450$^{+}$ & 0.053\\
\hline
$t_{\mathrm{min}}$ [d]  &  - & 0.500\\
\hline
$\mu$ [d$^{-1}$] & - & 0.640 \\
\hline
$D_{\mathrm{50}}$ [Gy] & - & 10.463 \\
\hline
$m$ & - & 10.000$^{+}$\\ 
\hline
$\mathit{COST}$ & 11.876 & 5.329\\
\hline
\end{tabular}
\caption{Best fitting parameters of the experimental data reported by Song \emph{et al.} \cite{song2015} and presented in figure \ref{fig_4} with the MSK and MSK$_{\rm vd}$ models. The minimum values the cost function reached with both models is also presented. The symbol * indicates that those parameter values were fixed, and the symbol + indicates that those parameters reach the edge of the window used in the constrained optimization.}
\label{table1}
\end{table}

The results of the Sobol sensitivity analysis, first-order and total-order indices for each parameter, are presented in Table \ref{table2}. Notice that Sobol indices have to verify $S\geq 0$ and $S_\mathrm{T} \geq S$: these conditions are slightly violated for two parameters with very low Sobol indices, which is attributed to the limited number of experiments run (5$\times$10$^4$). The model is locally quite insensitive to several parameters, which could have been fixed. Among the most sensitive parameters is $\mathrm{OER}_{I}$, which nonetheless was fixed to 2.5 for data fitting: while the fit could be improved by leaving $\mathrm{OER}_{I}$ as a free fitting parameter, we preferred the more conservative approach of fixing it to a value reported in the literature. Interestingly, the model is not sensitive to $\mathrm{OER}_{H}$. While this may seem puzzling, the reason behind it is that the best-fitting parameters lead to a tumor which at baseline has 55.5\% of the cells in P, 43.4\% in I, and only 1.1\% in H, therefore the insensitivity to $\mathrm{OER}_{H}$. On the other hand, the model is very sensitive to $D_{\mathrm{50}}$, which controls vascular damage. This can be interpreted as the model needing this parameter to fit the data, as corroborated by the failure of the MSK model without vascular damage to fit the experimental data.

\begin{table}[ht]
\begin{tabular}{|c|c|c|}
\hline
  & $S$ & $S_\mathrm{T}$ \\
\hline
$\alpha$ & 0.1949 & 0.2271\\
\hline
$\alpha / \beta$ & 0.0419 & 0.0487 \\
\hline
$\mathrm{OER}_{I}$ & 0.3984 & 0.4395\\
\hline
$\mathrm{OER}_{H}$ & 0.0000 & 0.0000 \\
\hline
$T_{\mathrm{D}}$ & 0.0007 & 0.0004\\
\hline
$T_{\mathrm{C}}$ & -0.0000 & 0.0001\\
\hline
$T_{\mathrm{h}}$ & 0.0091 & 0.0129\\
\hline
$f_{\mathrm{pro}}$ & 0.0740 & 0.0997\\
\hline
$\mathit{GF}$ & 0.0830 & 0.0966\\
\hline
$k_{\mathrm{m}}$ & 0.0000 & 0.0000 \\
\hline
$t_{\mathrm{min}}$ & 0.0102 & 0.0125\\
\hline
$\mu$  & 0.0164 & 0.0194 \\
\hline
$D_{\mathrm{50}}$ & 0.1132 & 0.1202 \\
\hline
$m$ & 0.0001 & 0.0001\\ 
\hline
\end{tabular}
\caption{Parametric sensitivity analysis of the model: first-order ($S$) and total-order ($S_\mathrm{T}$) Sobol sensitivity indices.}
\label{table2}
\end{table}

\subsection{Illustration of variation of TCPs with dose and time}

\begin{figure}[tb]
	\centering
	\includegraphics[width=10cm]{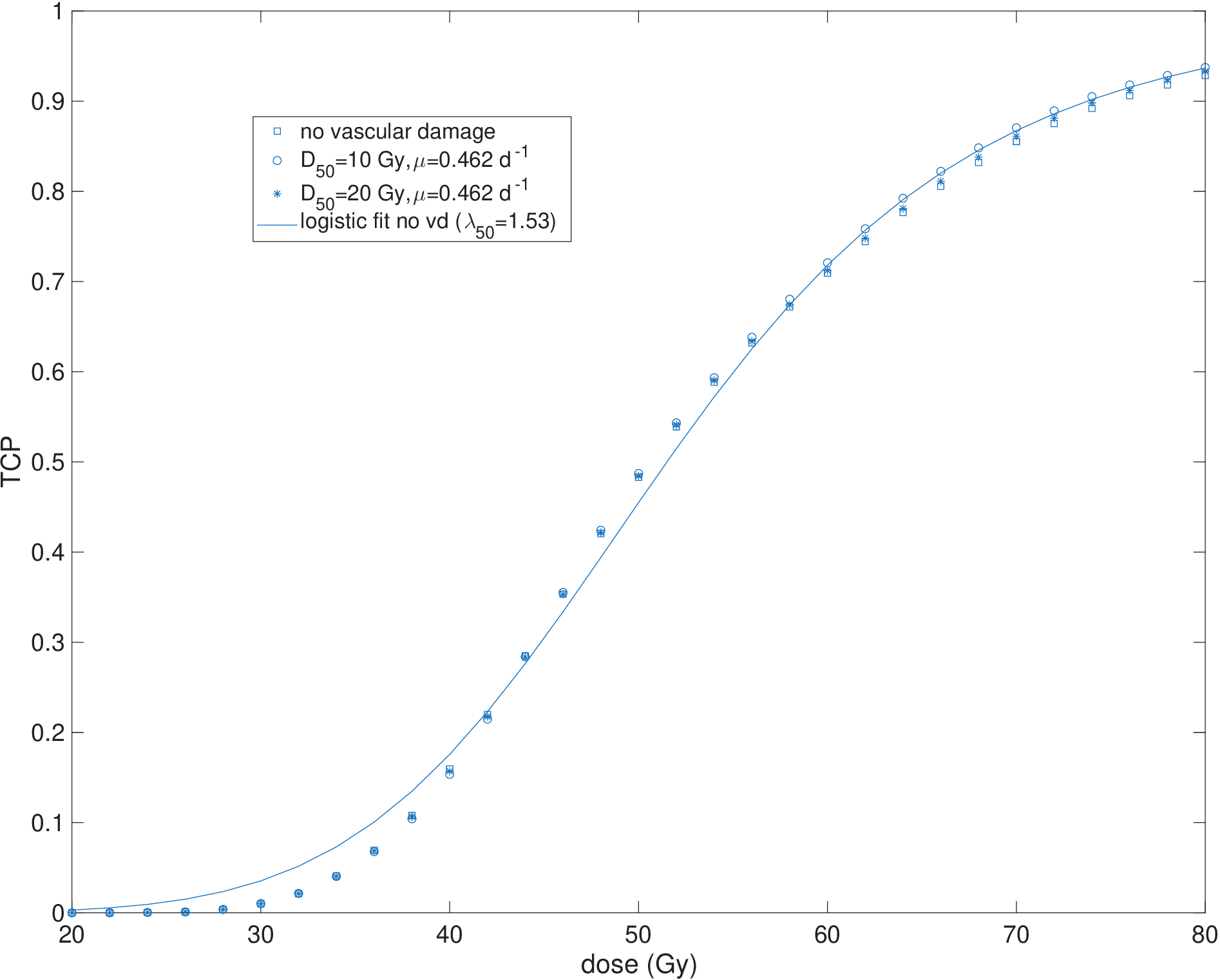}
	\caption{\label{fig_5}Evolution of the TCP with the dose for treatments delivering 2 Gy per fraction daily (no weekend breaks). Results are presented for no vascular damage and vascular damage assuming $D_{\mathrm{50}}$=10 and 20 Gy and vascular recovery rate $\mu$=0.462 d$^{-1}$. We also report the fit of the curve with no vascular damage to a logistic model $\mathit{TCP}=1/(1+(a/D)^{4\lambda_{50}})$.}
\end{figure}

In figure \ref{fig_5} we show the evolution of the TCP with the dose for treatments delivering 2 Gy per fraction daily (no weekend breaks). Results are presented for no vascular damage and vascular damage assuming $D_{\mathrm{50}}$ as 10 and 20 Gy and vascular recovery rate $\mu$=0.462 d$^{-1}$ ($\log 2/\mu=1.5$ d). Differences between the curves are minimal due to the small vascular damage contribution for this fractionation. We also report the fit of the curve with no vascular damage to the widely employed logistic model $\mathit{TCP}=1/(1+(a/D)^{4\lambda_{50}})$ \cite{bentzen1997}, which yielded values of dose at 50\% control of $a=51.5$ Gy and $\lambda_{50}=1.53$, which are consistent with a realistic TCP curve.

\begin{figure}[tb]
	\centering
	\includegraphics[width=16cm]{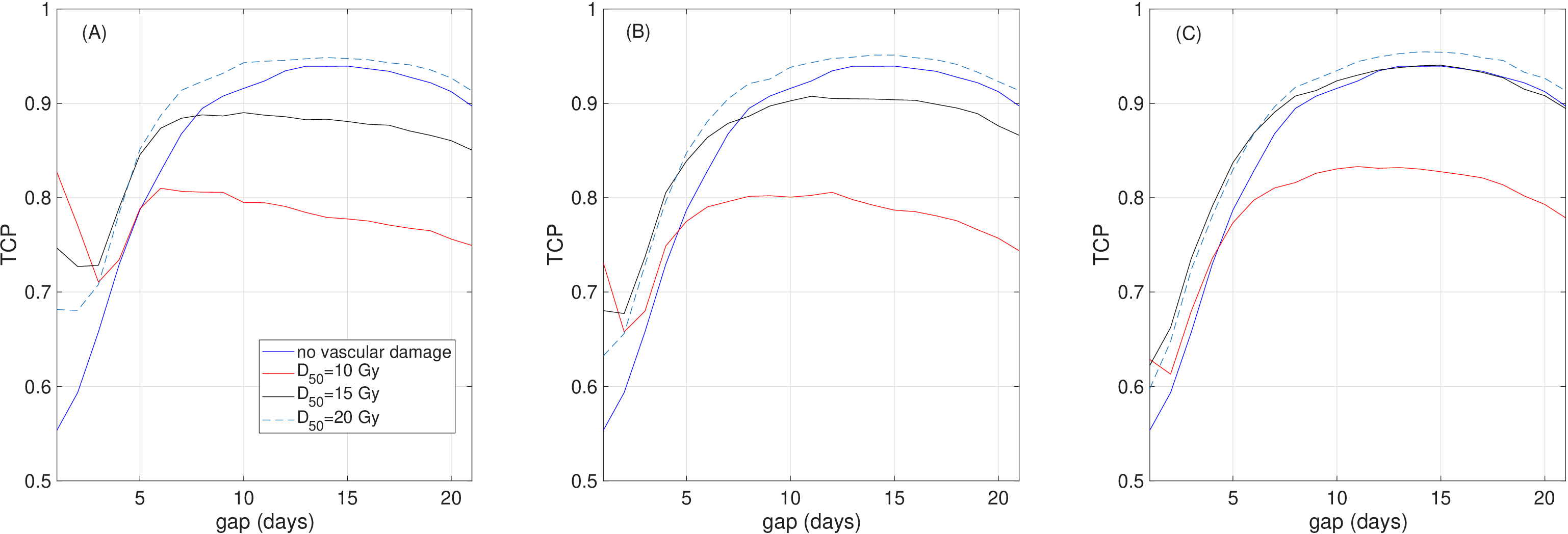}
	\caption{\label{fig_6}Evolution of the TCP with the time interfraction (gap) for a treatment delivering 16 Gy $\times$ 3. We include results for no vascular damage and vascular damage assuming $D_{\mathrm{50}}$=10, 15 and 20 Gy and vascular recovery rate $\mu$=0.462 (A), 0.924 (B), and 1.848 d$^{-1}$ (C).}
\end{figure}

More interestingly, in figure \ref{fig_6} we present the evolution of the TCP with the time interfraction (gap) for a treatment delivering 16 Gy $\times$ 3. We include results for no vascular damage and vascular damage assuming $D_{\mathrm{50}}$=10, 15 and 20 Gy and vascular recovery rate $\mu$=0.462, 0.924, and 1.848 d$^{-1}$. In the no vascular damage scenario, the curves present two clearly distinct regions, a region where reoxygenation dominates and the TCP increases with increasing gap (reoxygenating region), followed by a region where proliferation dominates and TCP decreases with increasing gap (proliferation region). This type of behavior has been previously studied in detail in \cite{gouw2024}. In general, the inclusion of vascular damage increased the TCP when the gap is small due to indirect cell death, but decreased the TCP at higher gaps because of compromised reoxygenation. Interestingly, the addition of vascular damage can also add complexity to the curve, by creating an earlier region where the hypoxification caused by vascular damage dominates and leads to a decrease of the TCP (hypoxification region). The lower the vascular damage (higher $D_{\mathrm{50}}$) or the faster vascular recovery (higher $\mu$), the more similar the curves become.

\section{Conclusions} \label{section_discussion}

In this study, we presented and validated a novel phenomenological extension of the compartmental MSK model \cite{jeong2013} that accounts for radiation-induced vascular damage and subsequent indirect cell death caused by high doses of radiation. The model includes time-dependent compartment capacities capturing the collapse and the subsequent recovery of the tumor vascular system, with dose-dependent compartment dynamics.

The main assumptions of the model (the functional form of vascular dynamics and dose-dependent vascular collapse) were validated using a previous mechanistic model \cite{pedro2019} of vascular damage based on numerically solving the reaction-diffusion of oxygen in tissues, and capillary collapse caused by endothelial cell death due to radiation. The model was fitted to experimental \emph{in vivo} data of \emph{indirect} tumor cell death from single-fraction treatments with doses ranging from 10 to 30 Gy \cite{song2015}. The model accurately reproduces the post-irradiation temporal drop in surviving fraction attributed to vascular collapse.

We also used the model to investigate how vascular damage can affect the evolution of TCP with dose, and more interestingly with the interfraction time in hypofractionated radiotherapy, qualitatively showing that it can add complexity to the dependence of TCP on the interfraction time due to the complex tradeoff between reoxygenation, proliferation, hypoxification due to vascular collapse, and indirect cell death. This part of the study was intended as just an illustration of the potential effect of vascular damage and was not at all exhaustive. The optimal delivery time of the fractions of a hypofractionated treatment was previously studied in \cite{gouw2024} using the MSK model including heterogeneous distributions of times, but experimental/clinical studies on the optimal delivery are scarce \cite{ikawa2021, kowalchuk2021, shibamoto2016, takai1993}. It seems interesting to analyze available and future data with this type of models in order to optimize treatment delivery.

This model provides a simple, computationally efficient framework to analyze the role of vascular damage and indirect cell death. It may find application in the analysis of experimental and clinical data of response to high-dose fractions of radiation like those used in SBRT.

\section*{Data availability statement}

Data and code are available in the GitHub repository: \url{https://github.com/juancho-pm/vascular_damage}.

\section*{Use of generative AI}
Google Gemini was used to improve the grammar and readability of the text written by the authors.

\section*{Acknowledgments}

This work was supported by grants PID2021-128984OB-I00 and PID2025-171737OB-I00 funded by MICIU/AEI/10.13039/501100011033 and by ERDF/EU.


\captionsetup[figure]{name=Supplementary Figure}
\setcounter{figure}{0}

\section*{Appendix}

\begin{figure}[H]
	\centering
	\includegraphics[width=12cm]{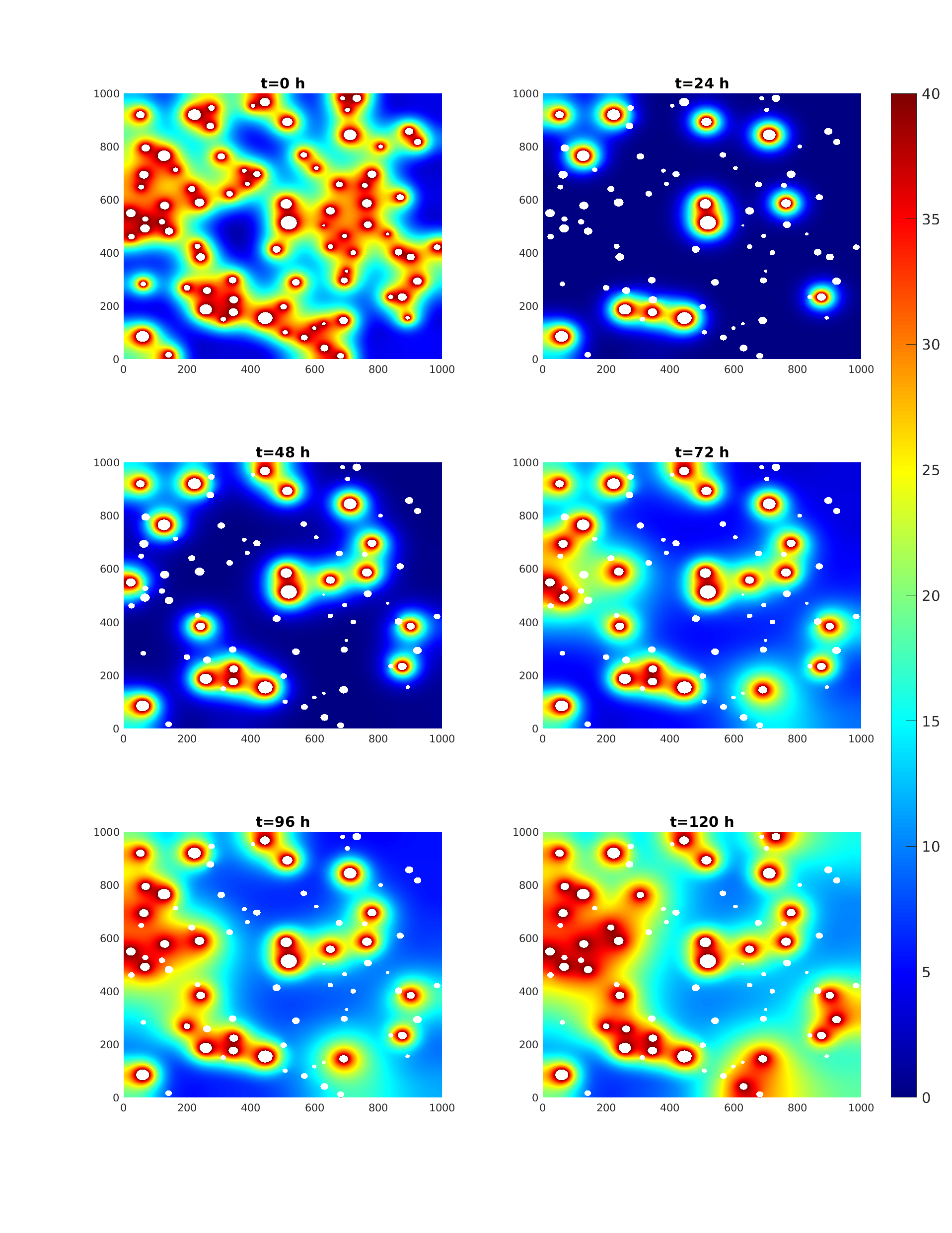}
	\caption{\label{fig_a1} Example of the simulation of the time evolution (0, 24, 48, 72, 96 and 120 h) of the oxygenation in a 2D square domain of 1 mm$^2$ with vascular fraction 0.04 irradiated with 10 Gy at $t$=0, obtained by solving equation (\ref{eq_u}) with the vascular damage model presented in \cite{pedro2019} and the parameters shown in that article. The rapid collapse and progressive recovery of the vessels is easily noticeable.}
\end{figure}

\end{document}